\documentclass[aps,pra,reprint,superscriptaddress,longbibliography,floatfix]{revtex4-2}
\usepackage{amsmath,amssymb,graphicx}
\usepackage[colorlinks=true,allcolors=blue]{hyperref}
\newcommand{\college}{College of Physics and Materials Science, Tianjin Normal University, Tianjin 300387, China}
\newcommand{\intercenter}{Interdisciplinary Center, Tianjin Normal University, Tianjin 300387, China}
\begin{document}
\title{Two-particle collisions reveal a driven site invisible to single particles}
\author{J. W. Liu}\affiliation{\college}
\author{S. Y. Li}\affiliation{\college}
\author{Y. M. Zhang}\affiliation{\college}
\author{J. Zhou}\affiliation{\college}
\author{F. X. Di}\affiliation{\college}
\author{R. Wang}\affiliation{\college}
\author{X. Z. Zhang}\email{zhangxz@tjnu.edu.cn}\affiliation{\college}\affiliation{\intercenter}
\begin{abstract}
When a single energy-lowering harmonic drives a site and one drive quantum exceeds the single-particle bandwidth, a lone particle crosses it with the same transmission amplitude and phase as on a clean chain. Two unbound bosons can reveal the invisible site by losing one quantum between them in a collision. If the outgoing pair lies in the two-particle continuum, the exact loss amplitude is the drive strength times a matrix element of the density operator at the site. Reversing one outgoing momentum leaves both particle energies unchanged, but it can change how fast the particles separate. The reversal can shift the interaction peak because the optimal repulsion is $(\hbar/a)$ times the geometric mean of the incoming and outgoing relative speeds, with $a$ the lattice spacing. The same matrix element can vanish at finite momentum transfer. The contributions from the incoming and outgoing scattering waves cancel when the pair preserves its center-of-mass velocity, even if both individual group velocities change. For opposite incident momenta this zero meets the one required by particle-number conservation. Near the merged zero at finite nonzero repulsion, the monochromatic intensity vanishes as the fourth power of the outgoing total momentum along the energy shell. With finite wave packets, reversing one detector shifts the interaction peak, while scanning along a single energy shell resolves a dip within one detector arm.
\end{abstract}

\maketitle

\section{Introduction}
\label{sec:intro}
A particle crossing a periodically driven site can gain or lose energy in multiples of the drive quantum~\cite{LiReichl1999,Moskalets2002}. Consider a site driven by a single harmonic that couples each state only to states one quantum lower in energy. Suppose this step exceeds the single-particle bandwidth. There is no propagating final state for a particle that loses a quantum, and the drive cannot return it to its incident energy. Longhi showed that the site is then invisible to a single particle. The transmitted wave has exactly the amplitude and phase it would have on a clean chain~\cite{Longhi2017,LonghiPinotti2022}. Sending two noninteracting particles changes nothing. The local density acts on either particle separately, leaving the other as a spectator. If the two particles collide at the site, however, they can share an energy loss too large for either one alone. In which directions does the pair emerge?

Collisions can redistribute energy in driven lattices~\cite{Bilitewski2015,Reitter2017} and change how two atoms diffract from a pulsed standing wave~\cite{Becker2026}. Several studies of pair scattering from a driven impurity start with a bound pair. Such pairs exist on a lattice even for repulsive interactions~\cite{Winkler2006}. A local drive can filter them~\cite{Hubner2022,Hubner2023} or protect a slow pair against conversion~\cite{Hubner2024}. In an attractive chain, Ahmadi \emph{et al.} studied how an incident bound pair passes a driven impurity or breaks apart there~\cite{Ahmadi2026}. A field quench can also dissociate a pair~\cite{ZhangLinSong2016Quench}. Here the particles approach and leave the site in unbound scattering states. To lose more than the one-particle bandwidth, both must change momentum. Energy conservation alone leaves their directions undetermined.

We solve the Floquet scattering problem for two bosons with nearest-neighbor hopping and on-site repulsion. When the drive only lowers energy, a single application of the local density operator $n_0$ supplies the entire source for the first lower sideband. At any finite drive strength the amplitude for losing one quantum is therefore the drive strength times the matrix element of $n_0$ between the incoming and outgoing scattering states. Consider reversing one of two momentum-resolved detectors. The two measured energies stay the same, but two particles moving apart can have a much larger relative speed than two moving in the same direction. Reversing the detector thus changes the outgoing collision phase shift and can move the maximum to a different repulsion. The same matrix element predicts directions in which scattering vanishes. At finite momentum transfer the contributions from the incoming and outgoing waves cancel when the pair preserves its center-of-mass velocity, the average of its two asymptotic group velocities. Neither particle need retain its own velocity. Finite-ring matrix elements and wave-packet propagation show how these rules appear in signals resolved by direction and repulsion.

The remainder of this paper is organized as follows. Section~\ref{sec:model} gives the amplitude for losing one quantum. Sections~\ref{sec:peak} and~\ref{sec:node} use it to locate the scattering peaks and zeros. Sections~\ref{sec:pack} and~\ref{sec:scope} discuss what a finite detector collects and how the result depends on the drive. Appendices~\ref{app:form}--\ref{app:packet} give the derivations and numerical details.

\section{Energy exchange at a single driven site}
\label{sec:model}
Two identical bosons hop along an infinite chain with nearest-neighbor hopping amplitude $J>0$. Double occupancy costs an energy $U\geq0$. An oscillating potential couples to the density at site 0. With the lattice spacing and $\hbar$ set to one, the Hamiltonian reads
\begin{align}
 H(t)&=H_U+\lambda e^{i\Omega t}n_0,\label{eq:drive}\\
 H_U&=-J\sum_j(b^\dagger_{j+1}b_j+\mathrm{H.c.})
       +\frac{U}{2}\sum_j n_j(n_j-1).
 \label{eq:hu}
\end{align}
Here $b_j$ annihilates a boson at site $j$, $n_j=b_j^\dagger b_j$, and $\Omega>0$ is the angular frequency of the drive. We choose the time origin so that $\lambda$ is real. The real and imaginary parts oscillate in quadrature, with the imaginary part alternating between gain and loss. Together they give a single harmonic, $e^{i\Omega t}$, which couples a state at energy $E$ to the sideband at $E-\Omega$. We call this a one-way drive. A real sinusoidal potential allows both upward and downward transitions and can give transmission resonances~\cite{Thuberg2016,Reyes2017}. Temporal potentials with no scattering also exist in the continuum~\cite{LonghiDellaValle2013}.

The one-particle dispersion is $\epsilon(k)=-2J\cos k$, with group velocity $\epsilon'(k)=2J\sin k$. We take $4J<\Omega<8J$, between the one- and two-particle bandwidths. A single particle that loses one quantum falls below its band. With no upward step to restore its energy, its elastic transmission remains that of the clean chain. For two particles the continuum runs from $-4J$ to $4J$. An incident pair with $\Omega-4J<E_i<4J$ can lose one quantum and leave at $E_f=E_i-\Omega$. A second loss would take it below the continuum. The repulsively bound pair band lies at positive energy~\cite{Valiente2008} and provides no outgoing channel at $E_f<0$.

\begin{figure}[t]
\centering\includegraphics[width=\columnwidth]{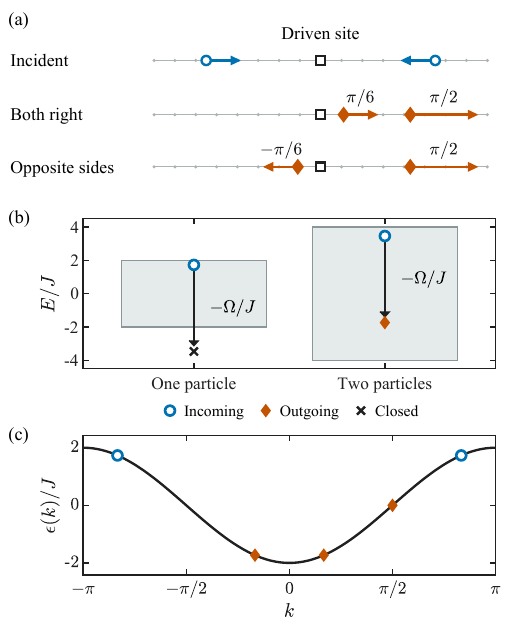}
\caption{Two bosons share the loss of one drive quantum. (a) The incident bosons approach the driven site (square) with momenta $\pm5\pi/6$. One leaves with $p_1=\pi/2$ and the other with either $p_2=\pi/6$ or $p_2=-\pi/6$. Arrows show the group velocities. (b) Shading marks the one-particle band and the two-particle scattering continuum on the infinite chain. After a loss of $\Omega=3\sqrt3J$, a particle incident at $\sqrt3J$ would lie below the band (cross). The pair can lose the same quantum and remain in the continuum at $E_f=-\sqrt3J$. (c) Incident (open circles) and outgoing (diamonds) momenta on $\epsilon(k)=-2J\cos k$. The two choices of $p_2$ have the same energy.}
\label{fig:energies}
\end{figure}

In Fig.~\ref{fig:energies} each incident boson has energy $\sqrt{3}J$, with momenta $\pm5\pi/6$. After losing one quantum the pair can emerge with energies zero and $-\sqrt{3}J$. The individual losses are $\sqrt{3}J$ and $2\sqrt{3}J$, together precisely $\Omega=3\sqrt{3}J$. This energy balance already holds at $U=0$, yet the transition amplitude vanishes there. Each term in $n_0$ fixes one particle at the origin and leaves the momentum of the other unchanged between free states. The collision allows both momenta to change in the same transition.

Only the first lower sideband supports inelastic propagation for the one-way drive at these incident energies. Write the wave as $\sum_m e^{-i(E_i-m\Omega)t}|\psi_m\rangle$, with incidence only at $m=0$. Its Fourier components obey~\cite{Shirley1965,Sambe1973}
\begin{equation}
 (E_i-m\Omega-H_U)|\psi_m\rangle=\lambda n_0|\psi_{m-1}\rangle .
 \label{eq:rec}
\end{equation}
Each component receives amplitude only from the component one quantum higher in energy~\cite{LonghiDellaValle2017}. With outgoing boundary conditions there is no incident wave above $E_i$. Thus $|\psi_0\rangle$ is just the scattering state $|i^{(+)}\rangle$ of the uniform interacting chain. The only source at $E_f$ is therefore $\lambda n_0|i^{(+)}\rangle$. Projection onto an outgoing channel $f$ of $H_U$ gives
\begin{equation}
 T_{fi}^{(1)}=\lambda\langle f^{(-)}|n_0|i^{(+)}\rangle .
 \label{eq:tfi}
\end{equation}
The superscript $(1)$ denotes the first lower sideband. We have omitted the energy-conserving delta function. The drive can excite evanescent components at $m\geq2$, where the sideband energies lie below the two-particle spectrum. Each action of the drive lowers the energy, so no path from these components leads back to $m=1$. Equation~(\ref{eq:tfi}) is exact and linear in $\lambda$ at any finite drive strength.

\section{Relative speeds set the interaction maximum}
\label{sec:peak}
Keep one detector at $p_1=\pi/2$ in Fig.~\ref{fig:energies}. A second detector at $p_2=\pi/6$ collects a particle moving to the right at $J$, while the first particle moves right at $2J$. Turn the second detector around, to $p_2=-\pi/6$, and the particles move to opposite sides at velocities $2J$ and $-J$. Although the two energies are unchanged, the relative speed has risen from $J$ to $3J$. The outgoing collision phase is therefore different in the two channels.

Write the two momenta as $k_{1,2}=K/2\pm q$ modulo $2\pi$, with $-\pi<K<\pi$ and $0<q<\pi$. The particles interact only when their relative separation $r=x_1-x_2$ vanishes. The repulsion shifts the phase of their even relative wave by $\delta$~\cite{Valiente2008},
\begin{equation}
 \phi_{Kq}(r)=\cos(q|r|-\delta),\qquad \tan\delta=U/v ,
 \label{eq:phase}
\end{equation}
where $v=|\epsilon'(k_1)-\epsilon'(k_2)|=4J\cos(K/2)\sin q$ is the relative speed. At the same $U$, two particles that approach one another slowly acquire a larger phase shift. We consider propagating relative waves with $v>0$ in both channels, excluding the band edges and the flat relative band at $|K|=\pi$.

To form the matrix element of $n_0$, hold one particle at the origin and sum over the position of the other. Equation~(\ref{eq:phase}) splits each relative wave into a cosine, $\cos(qr)\cos\delta$, and a sine, $\sin(q|r|)\sin\delta$. The sine is the part produced by the collision. In the sum, the cosine-cosine and sine-sine products require a momentum common to the two pairs. This would leave one particle to supply the entire energy $\Omega>4J$. Only the two cross terms survive, one containing the sine of the incoming wave and the other the sine of the outgoing wave.

Let $v_i$ and $v_f$ be the incoming and outgoing relative speeds. For symmetric standing waves normalized to one in a box of $L$ sites, write $\mathcal F_{fi}=\lim_{L\to\infty}L^2\langle f|n_0|i\rangle$. At fixed incoming and outgoing momenta, the two cross terms have the same dependence on $U$ through their collision phases. Factoring out this dependence leaves a coefficient $C_{fi}$ determined by the four momenta (Appendix~\ref{app:form}),
\begin{equation}
 \mathcal F_{fi}= C_{fi}\frac{U}{\sqrt{1+(U/v_i)^2}\sqrt{1+(U/v_f)^2}} .
 \label{eq:fund}
\end{equation}
For $0<U<\infty$ the factor multiplying $C_{fi}$ is positive, so a zero at fixed momenta requires $C_{fi}=0$. In the scattering convention of Eq.~(\ref{eq:tfi}) the box-rescaled amplitude is $\lambda e^{-i(\delta_i+\delta_f)}\mathcal F_{fi}$. Its phase drops out on taking the modulus. At fixed momenta the flux and density of final states are independent of $U$, and the differential intensity follows the same curve in $U$ as $|\mathcal F_{fi}|^2$.

For $C_{fi}\ne0$, the peak position follows by writing Eq.~(\ref{eq:fund}) in terms of the two phase shifts, $\tan\delta_a=U/v_a$ for $a=i,f$. This gives
\begin{align}
 \mathcal F_{fi}&=C_{fi}\frac{v_i v_f}{v_i+v_f}\sin(\delta_i+\delta_f),
 \label{eq:sumphase}\\
 U_\star&=\sqrt{v_i v_f}.
 \label{eq:peak}
\end{align}
As $U$ runs from zero to infinity, each phase shift increases from zero to $\pi/2$. Their sum crosses $\pi/2$ just once, at $\tan\delta_i\tan\delta_f=1$, which gives Eq.~(\ref{eq:peak}). The amplitude grows linearly at weak repulsion and falls as $1/U$ at strong repulsion. The intensities at $U$ and $v_i v_f/U$ are in fact identical. Restoring the lattice spacing $a$ and the physical relative speeds gives $U_\star=(\hbar/a)\sqrt{v_i^{\rm phys}v_f^{\rm phys}}$.

\begin{figure}[t]
\centering\includegraphics[width=\columnwidth]{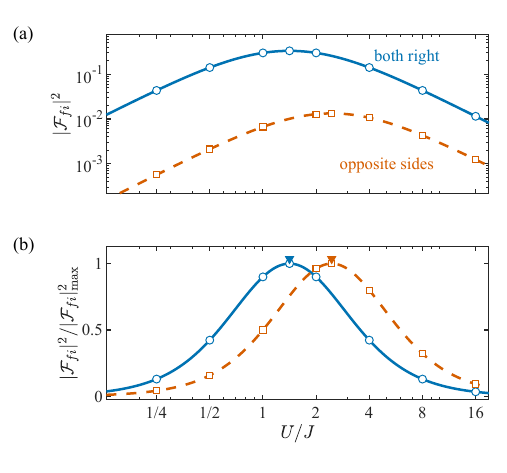}
\caption{Scattering into two directions at the same outgoing energies. The incident momenta are $\pm5\pi/6$, $\Omega=3\sqrt3J$, and $p_1=\pi/2$. For $p_2=\pi/6$ both bosons move right (solid curves, circles). For $p_2=-\pi/6$ they move to opposite sides (dashed curves, squares). (a) Squared matrix element $|\mathcal F_{fi}|^2$ in the box normalization of Eq.~(\ref{eq:fund}). (b) The same curves divided by their respective infinite-chain maxima. Triangles mark the peaks at $U_A=\sqrt{2}J$ and $U_B=\sqrt{6}J$. Curves give the infinite-chain solution. Circles and squares are density matrix elements squared on a periodic ring of $L=12000$ sites (Appendix~\ref{app:ring}).}
\label{fig:peaks}
\end{figure}

The incident relative speed in Fig.~\ref{fig:peaks} is $v_i=2J$, so reversing the second detector moves the peak from $\sqrt2J$ to $\sqrt6J$. The reversal also reduces its height. The squared matrix element reaches $1/3$ for particles moving right and only $1/75$ for particles moving to opposite sides [Fig.~\ref{fig:peaks}(a)]. Scaling each curve to its own maximum makes the displacement easier to see [Fig.~\ref{fig:peaks}(b)]. When the first detector selects a particle with zero group velocity, reversing the second leaves the outgoing relative speed unchanged, so the two peaks coincide if both directions have a nonzero amplitude.

At infinite repulsion the particles cannot pass one another. In one dimension their spatial wave function is then a free-fermion wave function multiplied by a sign that depends on their ordering~\cite{Girardeau1960,Rigol2004}. The signs from the two states cancel in a matrix element of the density operator. Acting on two free fermions, a one-body density again leaves one momentum unchanged, closing the loss channel. The mapping preserves density matrix elements even though the bosonic and fermionic momentum distributions can differ. Signatures of impenetrability also appear in lattice-walk density correlations~\cite{Lahini2012} and in strongly repulsive one-dimensional Bose gases~\cite{Paredes2004}.

\section{Dark directions in the outgoing pair}
\label{sec:node}
\begin{figure}[t]
\centering\includegraphics[width=\columnwidth]{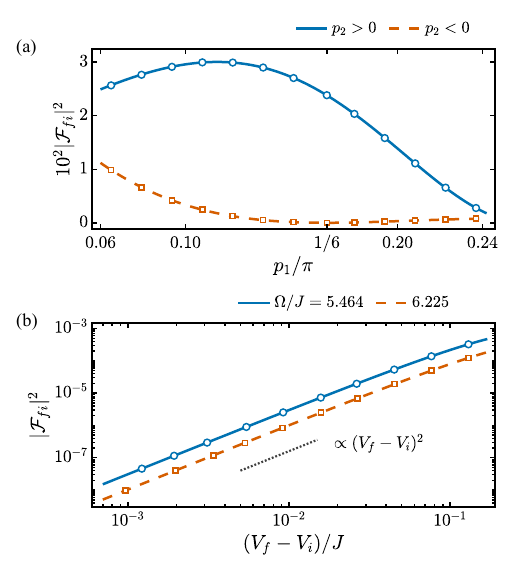}
\caption{A dark direction at finite momentum transfer. Both panels show $|\mathcal F_{fi}|^2$ for incoming momenta $(5\pi/6,-2\pi/3)$, $U=1.3J$, and unit lattice spacing. (a) At $\Omega=2(1+\sqrt3)J$ the outgoing momenta obey $\cos p_1+\cos p_2=(1+\sqrt3)/2$. At $p_1=\pi/6$ the channel with $p_2<0$ is dark. The channel with the opposite $p_2$ has the same energies and finite intensity. (b) For $p_2<0$, scanning $p_1$ along either energy shell gives $|\mathcal F_{fi}|^2\propto(V_f-V_i)^2$ near the separated zero (dotted guide, slope two). On the second shell, $\Omega/J\simeq6.225$, the zero is at $p_1=\pi/12$ and $2J\sin p_2=2V_i-2J\sin p_1$. Both particle velocities change there. Lines give the infinite-chain solution and symbols the periodic-ring result at $L=12000$. In (a) we plot each ring point at its target momentum. Its quantized momentum differs slightly, leaving a small residual at the continuum zero.}
\label{fig:node}
\end{figure}

An outgoing pair can carry exactly the required energy and still have zero scattering amplitude. In Fig.~\ref{fig:node}(a) two bosons enter with momenta $(5\pi/6,-2\pi/3)$. The pair $(\pi/6,-\pi/3)$ would carry away the correct energy after a loss of $\Omega=2(1+\sqrt{3})J$. Its total momentum would change from $\pi/6$ to $-\pi/6$, while its velocities would remain $J$ and $-\sqrt{3}J$. The amplitude for this direction vanishes at any repulsion. We call such a direction dark. Reversing the second momentum to $+\pi/3$ restores a finite signal at $U=1.3J$ without changing either outgoing energy.

Must each boson keep its velocity for a direction to be dark? On the second energy shell in Fig.~\ref{fig:node}(b), at $\Omega/J\simeq6.2254$, the velocities change from $(1,-1.732)J$ to $(0.518,-1.250)J$. Only their mean, $-0.366J$, stays the same. This pair is dark as well.

In channel $a=i,f$ the center-of-mass velocity is $V_a=[\epsilon'(k_{a1})+\epsilon'(k_{a2})]/2$. Equivalently, $V_a=(\partial E_a/\partial K_a)_{q_a}$, since changing $K_a$ at fixed $q_a$ shifts both momenta by the same amount. Write $Q=(K_i-K_f)/2$ and $d_a=\cos(K_a/2)$. Adding the two cross terms of Sec.~\ref{sec:peak} gives the coefficient in Eq.~(\ref{eq:fund}) in terms of the momentum transfer and the change in center-of-mass velocity (Appendix~\ref{app:form}),
\begin{equation}
 C_{fi}=\frac{\sin Q\,(V_f-V_i)}{2J^2 d_i d_f D}.
 \label{eq:node}
\end{equation}
The dimensionless denominator $D$ in Eq.~(\ref{eq:ap-den}) can vanish only if the two pairs share a momentum, which the loss $\Omega>4J$ precludes. At $K_f=K_i$ the zero-momentum component of the density is the total particle number. It acts as twice the identity in the two-particle sector, so its matrix element vanishes between states of different energies. At finite momentum transfer the two cross terms still cancel if $V_f=V_i$. For a quadratic dispersion the center-of-mass velocity determines the total momentum. In the cosine band $V_a=2J\cos q_a\sin(K_a/2)$ also depends on the relative momentum. Two pairs can therefore have the same center-of-mass velocity at different total momenta.

For the cosine band the center-of-mass velocity on a shell of energy $E_a$ is $V_a=-(E_a/2)\tan(K_a/2)$. Thus the incident pair determines where to look for the cancellation. Setting $V_f=V_i$ gives
\begin{equation}
 K_v=2\arctan\!\left[\frac{E_i}{E_f}\tan\frac{K_i}{2}\right],
 \qquad E_f=E_i-\Omega .
 \label{eq:dark_direction}
\end{equation}
Either prediction requires a propagating final pair. For $K_f=K_i$ the condition is $|E_f|<4J\cos(K_i/2)$, whereas for $K_f=K_v$ it is $E_f^2+4V_i^2<16J^2$ (Appendix~\ref{app:form}). For $4J<\Omega<8J$, both zeros lie in the propagating region for every incident pair with $E_i\geq\Omega/2$ and $v_i>0$. For $E_i<\Omega/2$, a propagating final state can still exist at $K_v$ when the energy at $K_f=K_i$ lies outside its band (Appendix~\ref{app:form}). The loss carries the pair across the band center, so $K_v$ and $K_i$ have opposite signs for nonzero $K_i$. In Fig.~\ref{fig:node}(a), where $E_f=-E_i$, the two momenta are exactly opposite.

The zeros meet at $K_i=K_f=0$. Changing $K_i$ at fixed energy moves them apart, one along $K_f=K_i$ and the other in the opposite direction along $K_f=K_v$ [Fig.~\ref{fig:node_merger}(a)]. At $K_i=0$ the number-conservation zero eliminates the constant term of the expansion about $K_f=0$. Inversion leaves both the relative density factor $\cos(K_f r/2)$ and the hopping $2J\cos(K_f/2)$ unchanged under $K_f\to-K_f$. The matrix element is thus even in $K_f$ and has no linear term. To find the first surviving term we expand Eq.~(\ref{eq:node}),
\begin{equation}
 \left.C_{fi}\right|_{K_i=0}=\frac{E_f}{\Omega^2}K_f^2+O(K_f^4/J).
 \label{eq:merging_nodes}
\end{equation}
Throughout the open channel $E_f/\Omega^2$ is nonzero. For $0<U<\infty$, the amplitude therefore begins at second order in $K_f$ and the intensity grows as $K_f^4$. Near either separated zero the intensity grows quadratically with displacement along the shell.

The order of the zero also determines how the collected intensity grows with aperture [Fig.~\ref{fig:node_merger}(b)]. For a monochromatic incident pair, the spectral weight within a half-width $b$ in total momentum is
\begin{equation}
 \mathcal W(b)=\int_{K_v-b}^{K_v+b} dK_f\,
                    \frac{J}{v_f}|\mathcal F_{fi}|^2 .
 \label{eq:shell_aperture}
\end{equation}
Here $1/v_f$ is the density of relative-momentum states per unit final energy. Integrating a quadratic minimum gives $\mathcal W\propto b^3$ at a separated velocity zero. At the merged zero the quartic minimum gives $\mathcal W\propto b^5$. To see the cubic law the aperture must resolve the separation, $b\ll|K_v-K_i|$. An aperture wide enough to cover both zeros can give a slope close to five while they are still apart. Appendix~\ref{app:ring} compares the finite-ring sums in the figure with the continuum integral. A spread in incident total momentum also shifts the dark direction across the source and can partly fill the minimum. For a narrow incoherent source the monochromatic law is recovered when this shift is small compared with $b$ and the local expansion still holds (Appendix~\ref{app:form}). We consider coherent incident packets and rectangular detector windows in Sec.~\ref{sec:pack}.

The drive need not act on a single site. If several sites carry the same harmonic, the perturbation is $e^{i\Omega t}\sum_j\lambda_j n_j$. Translating the density between eigenstates of $H_U$ supplies a phase, so the spatial profile enters the amplitude through $\sum_j\lambda_j e^{i(K_i-K_f)j}$. Wherever this factor is nonzero, the peak in Eq.~(\ref{eq:peak}) and the velocity-matching zero stay at the same positions. The drive profile can introduce zeros of its own.

\section{Momentum-resolved signals from finite wave packets}
\label{sec:pack}

\begin{figure}[t]
\centering\includegraphics[width=\columnwidth]{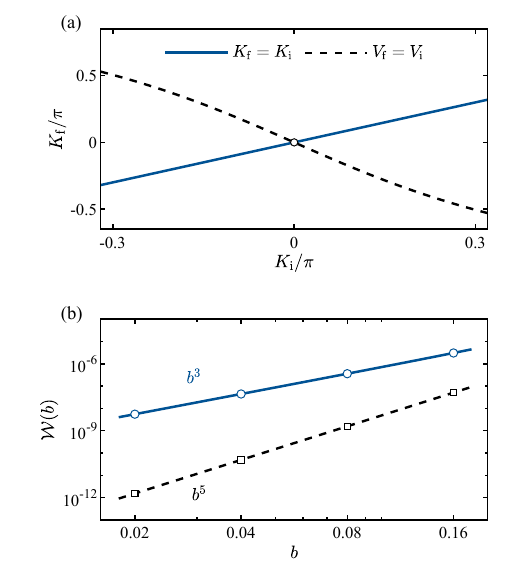}
\caption{Two zeros separate as the total incident momentum varies at fixed energies $E_i=2\sqrt{3}J$ and $E_f=-\sqrt{3}J$ (unit lattice spacing). (a) Number conservation gives the line $K_f=K_i$ (solid). Matching the center-of-mass velocities gives $K_f=K_v$ (dashed). (b) Spectral weight $\mathcal W(b)$ in $|K_f-K_v|<b$ on the outgoing energy shell for monochromatic incidence and $U=1.3J$. At $K_i=\pi/12$ the zeros are separated and the small-aperture weight grows as $b^3$ (solid). At $K_i=0$ they coincide and the weight grows as $b^5$ (dashed). Curves give the infinite-chain result. Circles and squares give sums over normalized eigenstates on a periodic ring of $L=24000$ sites (Appendix~\ref{app:ring}).}
\label{fig:node_merger}
\end{figure}

\begin{figure}[!t]
\centering\includegraphics[width=\columnwidth]{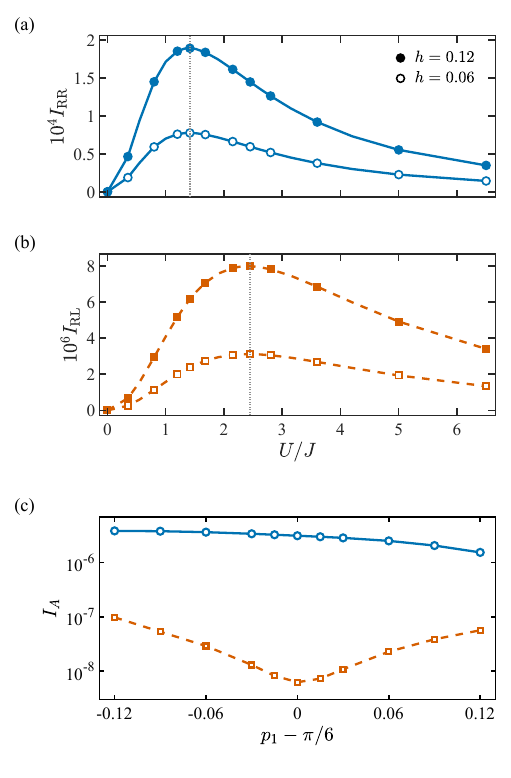}
\caption{Interaction peaks and a directional minimum for Gaussian packets of width $\sigma_x=7.5$ in lattice units on a periodic chain with $\lambda=J$. (a),(b) The packets start at $\mp40$ with momenta $\pm5\pi/6$, $\Omega=3\sqrt3J$, $L=320$, and $Jt_d=100$. The first window stays at $p_1=\pi/2$. The second selects a particle moving right at $p_2=\pi/6$ in (a) and left at $p_2=-\pi/6$ in (b). The vertical axes show $10^4 I_{\rm RR}$ and $10^6 I_{\rm RL}$, respectively. Filled and open symbols give momentum half-widths $h=0.12$ and $0.06$. Dotted lines mark the monochromatic predictions $U_A=\sqrt{2}J$ and $U_B=\sqrt{6}J$. (c) The packets start at $(-52,52\sqrt3)$ with momenta $(5\pi/6,-2\pi/3)$, $\Omega=2(1+\sqrt3)J$, $U=1.3J$, $L=384$, $Jt_d=120$, and $h=0.06$. The vertical axis shows $I_A$ for windows centered on $\cos p_1+\cos p_2=(1+\sqrt3)/2$, with $p_2>0$ for RR (circles) and $p_2<0$ for RL (squares). The RL signal takes its lowest sampled value at the window centered on the zero predicted for monochromatic incidence. In all panels the collected intensity $I_A=\mathcal I_A/N_{\rm in}$ comes from split-step propagation with $N_{\rm in}=1$. Lines join the sampled points.}
\label{fig:packet}
\end{figure}

Figure~\ref{fig:packet} shows what remains of the peak and the zero when two Gaussian packets collide near the driven site. Turning one detector around shifts the peak in $U$ [panels (a),(b)]. Keeping $U$ fixed and moving both detectors along one energy shell reveals the dip [panel (c)]. We collect either both particles on the right (RR) or one on each side (RL). For arrangement $A$, the joint intensity $\mathcal I_A$ includes a rectangle of half-width $h$ in each outgoing momentum and its image under particle exchange. We divide by the incident norm $N_{\rm in}=\langle\psi(0)|\psi(0)\rangle$ to obtain $I_A=\mathcal I_A/N_{\rm in}$. This choice matters for the one-way drive, which changes the norm during propagation. For a real potential $I_A$ is the ideal coincidence probability. Each rectangular window accepts a range of energies, whereas the aperture $b$ of Fig.~\ref{fig:node_merger} follows a single energy shell. Appendix~\ref{app:packet} specifies the packets and the collection windows.

For incident momenta $\pm5\pi/6$, one detector stays at $\pi/2$ while the other turns from $\pi/6$ to $-\pi/6$. This reversal preserves the energy interval accepted by each detector. At $h=0.12$ the finite-window maxima occur at about $1.40J$ in the RR arm and $2.41J$ in the RL arm, close to the monochromatic predictions $U_A=\sqrt{2}J$ and $U_B=\sqrt{6}J$. The fine-time-step values at these two reference settings are $1.9\times10^{-4}$ for RR at $U_A$ and $7.9\times10^{-6}$ for RL at $U_B$ (Appendix~\ref{app:packet}). The lower RL signal is consistent with the weaker peak in Fig.~\ref{fig:peaks}(a). Moving the collision thirty sites away from the drive reduces the signal in both energy-loss windows by more than three orders of magnitude. The packets still meet, but their overlap at the driven site is small.

For the scan along the energy shell we choose incident momenta $(5\pi/6,-2\pi/3)$ and $U=1.3J$ [Fig.~\ref{fig:packet}(c)]. The incident total momentum is centered at $K_i=\pi/6$, so the velocity-matching zero is separated from the number-conservation zero. In the RL arm the lowest sampled intensity occurs at the predicted center $(p_1,p_2)=(\pi/6,-\pi/3)$, where the window with $h=0.06$ collects $6.25\times10^{-9}$ of the incident norm. Moving $p_1$ by $-0.06$ or $+0.06$ within the same arm and adjusting $p_2$ to stay on the energy shell raises the intensity to 4.66 or 3.65 times its central value, respectively. Reversing the second detector at the center gives $3.13\times10^{-6}$ in the RR arm, 501 times the RL intensity at the same particle energies.

The peaks in Fig.~\ref{fig:packet}(a),(b) are broad, but two values of the repulsion suffice to distinguish how the two arms respond to $U$. In the ratio $R(U)=I_{\rm RR}(U)/I_{\rm RL}(U)$ the incoming collision factor is common to both arms and cancels. At fixed momenta Eq.~(\ref{eq:fund}) then gives $R(U)\propto [1+(U/3J)^2]/[1+(U/J)^2]$. Taking the ratio at $U_A$ and $U_B$ removes the remaining constant, including any relative detector efficiency that is independent of $U$. Monochromatic incidence gives $R(U_A)/R(U_B)=77/45$. For the packets the ratio is $1.707$ at $h=0.06$, within $0.24\%$ of that value.

\section{Momentum transfer and realizations of the drive}
\label{sec:scope}

The two detector settings in Fig.~\ref{fig:peaks} could also be distinguished with a density probe that resolves energy and momentum transfer~\cite{Roth2004,Caux2006,Sekino2021}. For a fixed incident $K_i$, a momentum transfer $P$ gives $K_f=K_i+P$ modulo $2\pi$. The relation $\cos q_f=-E_f/[4J\cos(K_f/2)]$ then determines the outgoing momenta up to exchange. The transfers for the two settings are $P=2\pi/3$ and $\pi/3$. Each carries weight proportional to $|\mathcal F_{fi}|^2/v_f$ and peaks at its own repulsion. A probe that sums over $P$ combines the two contributions. In elastic collisions of opposite-spin lattice fermions, one relative speed fixes the repulsion for maximum spin entanglement~\cite{ZhangSong2016Collision}. Energy exchange here gives the incoming and outgoing pairs different relative speeds, both of which enter the peak condition.

For atoms driven by a real potential $2g\cos(\Omega t)n_0$, only the energy-lowering harmonic contributes to the first-order loss amplitude, $g\langle f^{(-)}|n_0|i^{(+)}\rangle$. A path that uses an upward step must also take at least two downward steps for a net loss of one quantum. Such paths first enter the amplitude at order $g^3$. Away from additional resonances, the peak and zero of the one-way drive therefore appear in the leading, order-$g^2$ monochromatic probability. At the monochromatic zero the first-order amplitude vanishes, so a third-order amplitude can give a probability of order $g^6$. A finite window still accepts neighboring directions with probabilities of order $g^2$.

The dip within the RL arm persists for a real cosine drive. At $g=J/8$, the same shifts of $p_1$ by $-0.06$ and $+0.06$ along the shell raise the coincidence probability to 4.12 and 3.34 times its central value, respectively. Appendix~\ref{app:packet} gives the three window probabilities. At the center, even ideal detectors would register on average just one RL coincidence per $8.8\times10^9$ incident pairs.

Adding an energy-raising harmonic of $5\%$ amplitude to the one-way drive roughly doubles the intensity in the RL window centered on the predicted zero. The RR window at the same energies gains just over $1\%$, bringing the RR-to-RL ratio down from 501 to 247. Two-atom quantum walks with site resolution and single-atom momentum measurements offer precedents for this kind of coincidence readout~\cite{Preiss2015,Bergschneider2019,Preiss2019}.

The two-boson wave equation also has an exact classical-wave representation. Take the particle coordinates as the two axes of a square lattice. The diagonal then carries the static potential $U$. The drive in Eq.~(\ref{eq:drive}) acts along both axes with twice its amplitude at the origin. A field symmetric under exchange of the axes represents the two bosons. This coordinate mapping was proposed for waveguide arrays~\cite{Longhi2011} and realized in a photonic lattice~\cite{Corrielli2013}. Electrical networks have also simulated two-boson motion~\cite{ZhangDi2021}, and complex modulation has been studied for frequency conversion~\cite{Koutserimpas2018}. In a classical realization $I_A$ is the collected classical intensity divided by the incident intensity. Assigning an unconditional quantum probability to the non-Hermitian one-way drive would require specifying its reservoirs.

Matching velocities plays a different role in pair transfer between ladder legs~\cite{ZhangJinSong2017Pair}. Here, matching the center-of-mass velocities cancels the two contributions to the matrix element of the local density between unbound states of different energies. Static impurity diffraction concerns scattering at a single energy~\cite{Braak2014}. The peak and zero derived here use the on-site collision phase shift and the cosine dispersion. Longer-range hopping modifies the dispersion~\cite{Piil2007}, and nearest-neighbor interactions modify the phase shift~\cite{Valiente2009}.

\section{Conclusion}
Two bosons can reveal a driven site invisible to a single particle by leaving the site with less energy than they brought in. Their collision allows both momenta to change in one transition. The same matrix element of the local density operator determines where this signal peaks and where it disappears. In a direction with finite scattering, the amplitude peaks as a function of repulsion where the two collision phase shifts sum to $\pi/2$. The incoming and outgoing contributions cancel at finite momentum transfer when the pair leaves with its incident center-of-mass velocity. The exact one-quantum result applies to the one-way drive for $4J<\Omega<8J$ in the chain with nearest-neighbor hopping and on-site repulsion. For a weak real cosine drive away from additional resonances, the same matrix element sets the leading loss amplitude. For finite wave packets, the separated zero appears as a dip within one arm, and reversing a detector shifts the measured peak. The momentum transfer thus carries information about the collision that the energy loss alone leaves unresolved.

\begin{acknowledgments}
This work was supported by the National Natural Science Foundation of China under Grant Nos.~12675024 and 12275193.
\end{acknowledgments}

\section*{Data availability}
The data and code supporting the results of this study are available from the corresponding author upon reasonable request.

\appendix

\section{Local density between two scattering states}
\label{app:form}

To impose outgoing boundary conditions in Eq.~(\ref{eq:rec}), replace the incident energy $E_i$ by $z=E_i+i\eta$ with $\eta>0$. In the two-particle sector $H_U$ is bounded and $\|n_0\|\leq2$. Far up the energy ladder, the norm of the resolvent $(z-m\Omega-H_U)^{-1}$ thus falls at least as fast as $1/|m|$. Fix a negative index $m$ and iterate the homogeneous recursion from $m-N$ to $m$. The norm of the product is bounded by $C^N/N!$ for some constant $C$ independent of $N$. The source is confined to $m=0$. For the solution bounded as $m\to-\infty$, the product bound then forces $|\psi_m\rangle=0$ for every $m<0$ as $N\to\infty$. The incident scattering state of $H_U$ consequently supplies the entire source at $m=1$, namely $\lambda n_0|i^{(+)}\rangle$. Taking the outgoing boundary value gives Eq.~(\ref{eq:tfi}).

For symmetric coordinate wave functions the scalar product is $\sum_{x_1,x_2}\Psi_f^*(x_1,x_2)\Psi_i(x_1,x_2)$. Set $R=(x_1+x_2)/2$ and $r=x_1-x_2$. A state with center-of-mass wave $e^{iKR}$ has asymptotic momenta $K/2\pm q$ modulo $2\pi$, where $-\pi<K<\pi$ and $0<q<\pi$. Its energy is $E=-4J\cos(K/2)\cos q$. At this $K$ the hopping in $r$ is $J_K=2J\cos(K/2)$, so the relative wave obeys
\begin{equation}
 E\phi(r)=-J_K[\phi(r+1)+\phi(r-1)]+U\delta_{r,0}\phi(0).
 \label{eq:ap-relative}
\end{equation}
Away from $r=0$ the even solution is $\cos(q|r|-\delta)$. At contact, evenness reduces the difference equation to $2J_K\phi(1)=(U-E)\phi(0)$. Dividing by $\phi(0)$ and using $\phi(1)/\phi(0)=\cos q+\sin q\tan\delta$ gives $\tan\delta=U/v$, where $v=2J_K\sin q$. With unit standing-wave amplitude at large $|r|$, the solution reads
\begin{equation}
 \phi_{Kq}(r)=
 \frac{\cos(qr)+(U/v)\sin(q|r|)}{\sqrt{1+(U/v)^2}} .
 \label{eq:ap-wave}
\end{equation}
The incoming and outgoing scattering conventions each multiply this real standing wave by a constant phase at fixed momenta.

In a box of $L$ sites, a normalized coordinate wave approaches $(\sqrt{2}/L)e^{iKR}\phi_{Kq}(r)$ for large $L$. For states $i$ and $f$ write $Q=(K_i-K_f)/2$. In the coordinate basis $n_0=\delta_{x_1,0}+\delta_{x_2,0}$. Each delta function pins one coordinate at the origin and leaves a sum over the other. Combining the two sums gives
\begin{equation}
 \mathcal F_{fi}=4\sum_{r\in\mathbb Z}\cos(Qr)\phi_f(r)\phi_i(r).
 \label{eq:ap-dens}
\end{equation}
Two factors of two enter this expression. One counts the two choices of particle at the origin. The other comes from multiplying the two box normalizations by $L^2$. We evaluate the sum in the Abel sense, inserting $e^{-\eta|r|}$ and taking $\eta\to0^+$ after summing the full lattice. The cosine-cosine and sine-sine products in Eq.~(\ref{eq:ap-wave}) then give periodic delta functions at $Q\pm q_i\pm q_f=0$ modulo $2\pi$. For the sine product one can drop the absolute values because $\sin(q_i|r|)\sin(q_f|r|)=\sin(q_i r)\sin(q_f r)$. Every delta function sets one outgoing momentum equal to an incoming one. The other particle could then lose at most $4J$, less than the required $\Omega$.

Both remaining products contain one sine and one cosine. Their lattice sums have the form
\begin{align}
 S(a,b;Q)&=\sum_r\cos(Qr)\sin(a|r|)\cos(br)\nonumber\\
 &=\frac14\sum_{s,t=\pm1}\cot\!\left(\frac{a+sb+tQ}{2}\right)\nonumber\\
 &=\frac{\sin a}{2}\sum_{t=\pm1}
               \frac{1}{\cos(b+tQ)-\cos a}.
 \label{eq:ap-cot}
\end{align}
For $r>0$, expand the product into sines and use $\lim_{\eta\downarrow0}\sum_{r\ge1}e^{-\eta r}\sin(kr)=\frac12\cot(k/2)$ away from multiples of $2\pi$. This gives the middle line. Pairing the cotangents with opposite signs of $b+tQ$ gives the last line. The two sums now yield
\begin{align}
 \mathcal F_{fi}&=B_{fi}C_{fi},\quad
 B_{fi}=\frac{U}{\sqrt{1+(U/v_i)^2}\sqrt{1+(U/v_f)^2}},\nonumber\\
 C_{fi}&=4\left[\frac{S(q_i,q_f;Q)}{v_i}
              +\frac{S(q_f,q_i;Q)}{v_f}\right].
 \label{eq:ap-form}
\end{align}
The first term in $C_{fi}$ comes from the sine in the incident wave, the second from the sine in the final wave. Changing to flux or energy normalization introduces only factors independent of $U$ at fixed momenta.

For $a=i,f$ write $c_a=\cos q_a$ and $d_a=\cos(K_a/2)$. Putting the fractions in Eq.~(\ref{eq:ap-cot}) over a common denominator gives $S(q_i,q_f;Q)=\sin q_i(c_f\cos Q-c_i)/D$, with
\begin{align}
 D&=[\cos(q_f+Q)-c_i][\cos(q_f-Q)-c_i]\nonumber\\
  &=c_i^2+c_f^2-2c_i c_f\cos Q-\sin^2 Q.
 \label{eq:ap-den}
\end{align}
The last expression is symmetric in $i$ and $f$, so both terms in $C_{fi}$ have the same denominator. A zero of $D$ would require one of the shared momenta excluded above. Substitution of $v_a=4Jd_a\sin q_a$ in Eq.~(\ref{eq:ap-form}) gives
\begin{equation}
 JC_{fi}D=\frac{c_f\cos Q-c_i}{d_i}
              +\frac{c_i\cos Q-c_f}{d_f}.
 \label{eq:ap-sum}
\end{equation}
Multiplying by $d_i d_f$ leaves $c_f(d_f\cos Q-d_i)+c_i(d_i\cos Q-d_f)$ on the right. With $Q=(K_i-K_f)/2$, the two differences in parentheses reduce to $\sin(K_f/2)\sin Q$ and $-\sin(K_i/2)\sin Q$, respectively. The remaining terms are proportional to the center-of-mass velocities $V_a=2Jc_a\sin(K_a/2)$. Hence
\begin{equation}
 C_{fi}=\frac{\sin Q\,(V_f-V_i)}{2J^2d_id_fD}.
 \label{eq:ap-dark}
\end{equation}
This expression assumes positive relative speeds in both channels. A relative band edge or the flat relative band at $K=\pi$ requires a separate limit.

For the incident pair $(5\pi/6,-5\pi/6)$, Eq.~(\ref{eq:ap-dark}) gives $C_{fi}=-\sqrt3/(2J)$ for $(\pi/2,\pi/6)$ and $-1/(6\sqrt3J)$ for $(\pi/2,-\pi/6)$. At the peak $U^2=v_iv_f$, the interaction factor reduces to $B_{fi}=v_iv_f/(v_i+v_f)$. The peak heights in the normalization of Eq.~(\ref{eq:ap-dens}) are therefore $|\mathcal F_{fi}|^2=1/3$ and $1/75$, respectively. For the incidence in Fig.~\ref{fig:node}(a), the channel $(\pi/6,\pi/3)$ has $C_{fi}=(\sqrt3-2)/J$.

A dark direction requires an outgoing state at the predicted momentum. For a given $K_f$ the energy determines $\cos q_f=-E_f/[4J\cos(K_f/2)]$. The number-conservation zero at $K_f=K_i$ thus has a solution in $0<q_f<\pi$ precisely when $|E_f|<4J\cos(K_i/2)$. For the other zero, combine $E_a=-4Jd_ac_a$ with the expression for $V_a$ to obtain $V_a=-(E_a/2)\tan(K_a/2)$. At fixed $E_f<0$, matching $V_f$ to $V_i$ fixes a unique $K_f=K_v$ in the principal interval. At that momentum,
\begin{equation}
 16J^2\cos^2q_f=E_f^2[1+\tan^2(K_v/2)]=E_f^2+4V_i^2 .
 \label{eq:ap-access}
\end{equation}
A propagating relative wave therefore exists at $K_v$ if and only if $E_f^2+4V_i^2<16J^2$. Equality in either condition puts the outgoing pair at $v_f=0$. If $E_i\ge\Omega/2$, then $|E_f|\le E_i$, and both inequalities follow from $E_i<4J\cos(K_i/2)$ and $E_i^2+4V_i^2=16J^2\cos^2q_i<16J^2$ for an incident wave with $v_i>0$. For an example below this threshold, take $E_i=1.5J$, $\Omega=5J$, and $K_i=\pi/2$. At $K_f=K_i$, $|E_f|=3.5J$ exceeds the relative-band half-width $2\sqrt2J$. The velocity-matching zero is still accessible, since $V_i=-0.75J$ gives $E_f^2+4V_i^2=14.5J^2<16J^2$.

To see how the zeros meet, hold the energies fixed away from the band edges and expand in $\kappa=|K_i|+|K_f|$ about $K_i=K_f=0$. From Eq.~(\ref{eq:ap-den}), $D=D_0+O(\kappa^2)$ with $D_0=(\Omega/4J)^2$. Also $d_a=1+O(K_a^2)$, $\sin Q=(K_i-K_f)/2+O(\kappa^3)$, and $V_f-V_i=(E_iK_i-E_fK_f)/4+O(J\kappa^3)$. Equation~(\ref{eq:ap-dark}) becomes
\begin{equation}
 C_{fi}=\frac{(K_i-K_f)(E_iK_i-E_fK_f)}{\Omega^2}
             +O(\kappa^4/J).
 \label{eq:ap-merger}
\end{equation}
Each of the two linear factors vanishes along one of the dark directions to this order. At $K_i=0$ their product gives Eq.~(\ref{eq:merging_nodes}). Since $B_{fi}$ is smooth and nonzero near the origin for $0<U<\infty$, the leading intensity is proportional to $K_f^4$.

The transformation from $p_{1,2}=K_f/2\pm q_f$ to $(K_f,q_f)$ has unit absolute Jacobian. Counting each unordered pair once, with $0<q_f<\pi$, the integral over the energy delta function supplies $1/|\partial E/\partial q_f|=1/v_f$. The factor $J$ in Eq.~(\ref{eq:shell_aperture}) makes the weight dimensionless. Near a separated velocity zero write $C_{fi}=C'_v(K_f-K_v)+O[(K_f-K_v)^2/J]$, where the derivative $C'_v$ is taken along the energy shell. It is nonzero because $\partial V_f/\partial K_f=-E_f/[4\cos^2(K_f/2)]$ and $\sin Q\ne0$. At the merged zero the leading term is instead $(E_f/\Omega^2)K_f^2$. Squaring and integrating over the symmetric aperture gives
\begin{align}
 \mathcal W(b)&=\frac{2J}{3v_f}\,B_{fi}^2(C'_v)^2 b^3+O(b^5)
                     && (K_v\ne K_i),\nonumber\\
 \mathcal W(b)&=\frac{2J}{5v_f}\,B_{fi}^2
                   \frac{E_f^2}{\Omega^4}b^5+O(b^7)
                     && (K_v=K_i=0).
 \label{eq:ap-window}
\end{align}
In both coefficients $B_{fi}$ and $v_f$ are taken at the window center. To follow the crossover, write $x=K_f-K_v$ and $\Delta K=K_v-K_i$. Near merger Eq.~(\ref{eq:ap-dark}) is a smooth nonzero factor times $x(x+\Delta K)$. The relevant integral is $\int_{-b}^{b}x^2(x+\Delta K)^2\,dx=2(\Delta K)^2 b^3/3+2b^5/5$. The cubic term dominates for $b\ll|\Delta K|$. For $|\Delta K|\ll b\ll1$ the fifth power dominates even though the two zeros are distinct.

An incident momentum spread can fill the minimum. Consider an incoherent mixture at fixed $E_i$ with $K_i$ distributed narrowly about zero. At the nominal dark direction $K_f=0$, Eq.~(\ref{eq:ap-merger}) gives $C_{fi}=E_iK_i^2/\Omega^2+O(K_i^4/J)$. To leading order the mean intensity is $(B_0E_i/\Omega^2)^2\langle K_i^4\rangle$, where $B_0$ is $B_{fi}$ at $K_i=K_f=0$ and the average is over the incident distribution. With any fixed nonzero spread, a sufficiently narrow aperture collects this residual intensity over a width $2b$, giving weight proportional to $b$. For small nonzero $K_i$ the separation of the zeros is $|\Omega K_i/E_f|+O(|K_i|^3)$.

For example, use the energies and repulsion of Fig.~\ref{fig:node_merger} and a uniform distribution over $|K_i|\le0.004$. Let $\overline{\mathcal W}(b)$ denote the mean weight collected in $|K_f|<b$. Integrating the full matrix element gives an effective exponent $\log_2[\overline{\mathcal W}(2b)/\overline{\mathcal W}(b)]$ of $5.016$ at $b=0.064$ and $0.993$ at $b=0.00025$. With monochromatic incidence the exponent at the smaller aperture is still $5.000$. The wave packets in Sec.~\ref{sec:pack} retain coherence between incident momenta, which the mixture considered here lacks.

\section{Matrix elements on a finite ring}
\label{app:ring}

On a ring of even length $L$, the center-of-mass momentum is $K=2\pi n/L$. Taking either particle once around the ring gives $\phi(r+L)=(-1)^n\phi(r)$. At $r=L/2$ the even relative wave consequently has zero discrete derivative for even $n$ and a node for odd $n$. The allowed relative momenta satisfy
\begin{equation}
 qL/2-\arctan\!\left[\frac{U}{4J\cos(K/2)\sin q}\right]
       =\pi\left(m+\frac{n\bmod 2}{2}\right)
 \label{eq:ap-ringq}
\end{equation}
with integer $m$ and $0<q<\pi$. As $L$ increases we choose $m$ to approach the specified continuum momentum. Normalize the wave in Eq.~(\ref{eq:ap-wave}) over $r=-L/2,\ldots,L/2-1$ and call it $w_{Kq}(r)$, so that $\sum_r|w_{Kq}(r)|^2=1$. The two-particle state is then $L^{-1/2}e^{iK(x_1+x_2)/2}w_{Kq}(r)$. On the finite ring its density matrix element is exactly
\begin{equation}
 L^2\langle f|n_0|i\rangle
   =2L\sum_r\cos(Qr) w_f(r) w_i(r).
 \label{eq:ap-ringm}
\end{equation}
The discrete incoming and outgoing energies approach their continuum targets as the ring grows. We can thus obtain the continuum matrix element from a sequence of normalized states without assigning a linewidth to any finite-ring transition.

For Fig.~\ref{fig:node_merger}(b) we use the allowed values of $K_f$ on each ring. At each $K_f$ we choose the relative quantum number nearest the continuum target at $E_f$. We multiply the squared finite-ring matrix element by $J/v_f$ and integrate in $K_f$, interpolating linearly at the two ends of the aperture. On the $L=24000$ ring, the largest relative differences from the continuum integrals over $b=0.02,0.04,0.08,0.16$ are $5.1\times10^{-4}$ for $K_i=\pi/12$ and $2.1\times10^{-4}$ for $K_i=0$, to the precision shown.

\section{Wave-packet propagation and momentum collection}
\label{app:packet}

We label the sites on an even ring by $x=-L/2,\ldots,L/2-1$. Each initial orbital is proportional to $\exp[-(x-x_0)^2/(4\sigma_x^2)+ikx]$, with center $x_0$, central momentum $k$, and position width $\sigma_x$. We symmetrize the product of the two orbitals and normalize the pair to one. In the interaction scans the packets start at $-40$ and $40$ with momenta $5\pi/6$ and $-5\pi/6$, respectively, and width $\sigma_x=7.5$. The central velocities are $J$ and $-J$, so their centers reach the origin at $Jt=40$ in the group-velocity approximation. To estimate the initial bound-state population, we project onto the repulsively bound level in each total-momentum sector and sum the weights. This gives $2.8\times10^{-14}$ at $U_A=\sqrt2J$ and $7.0\times10^{-14}$ at $U_B=\sqrt6J$.

Write $H_{\rm kin}$ for the sum of the two kinetic energies and $P_{\rm c}$ for the projector onto $x_1=x_2$. The contact interaction and the drive $n_0 f(t)$ are both diagonal in position. A symmetric split step~\cite{Feit1982} therefore takes the form
\begin{align}
 S_{\Delta t}(t)&=e^{-iH_{\rm kin}\Delta t/2}
 e^{-iU P_{\rm c}\Delta t-i n_0 B(t)} e^{-iH_{\rm kin}\Delta t/2},\nonumber\\
 B(t)&=\int_t^{t+\Delta t}f(s)\,ds .
 \label{eq:split-packet}
\end{align}
For $f(t)=\lambda e^{i\Omega t}$ the integrated drive is $\lambda e^{i\Omega t}(e^{i\Omega\Delta t}-1)/(i\Omega)$. For $f(t)=2g\cos(\Omega t)$ it is $2g[\sin(\Omega(t+\Delta t))-\sin(\Omega t)]/\Omega$. We apply the kinetic half steps in Fourier space. In position space $n_0=\delta_{x_1,0}+\delta_{x_2,0}$, so a pair at $(0,0)$ feels twice the drive amplitude. The wave function propagates without renormalization.

To separate the outgoing arms, we use a right spatial window $w_R(x)$ that is zero for $x\le6$, rises as $\sin^2[\pi(x-6)/32]$ for $6<x<22$, and equals one for $x\ge22$. Its left counterpart is $w_L(x)=w_R(-x)$. Writing $w_Aw_B$ for $w_A(x_1)w_B(x_2)$, the masks for the two arrangements are $M_{\rm RR}=w_Rw_R$ and $M_{\rm RL}=w_Rw_L+w_Lw_R$. At time $t_d$ the Fourier amplitude in arm $A$ is $F_A(k_1,k_2)=\sum_{x_1,x_2} e^{-i(k_1x_1+k_2x_2)} M_A\psi(x_1,x_2,t_d)$. For a window centered at $(p_1,p_2)$, the intensity relative to the incident norm is
\begin{equation}
 I_A=\frac{2}{N_{\rm in}}\int_{p_1-h}^{p_1+h}\!\frac{dk_1}{2\pi}
       \int_{p_2-h}^{p_2+h}\!\frac{dk_2}{2\pi}\,
       |F_A(k_1,k_2)|^2 .
 \label{eq:packet-collection}
\end{equation}
The factor of two counts the disjoint rectangles related by exchange, which carry equal weight. We keep the window edges fixed as $L$ varies and integrate with 48 Gauss--Legendre nodes per momentum. For the interaction scans at $L=320$ and $h=0.12$, increasing the order to 64 changes each intensity by less than $10^{-12}$ in relative terms at the corresponding monochromatic peak.

For the interaction scans in Fig.~\ref{fig:packet}(a),(b), $L=320$ and $J\Delta t=1/16$. At $h=0.12$ both windows give less than $3\times10^{-18}$ at $U=0$. We compare RR at $U_A$ and RL at $U_B$. At the same time step, increasing $L$ from 320 to 448 changes each intensity by less than $0.09\%$. On the $L=384$ ring, halving $J\Delta t$ from $1/32$ to $1/64$ changes the two intensities by $0.04\%$ and $0.21\%$, giving $10^4 I_{\rm RR}=1.8991$ and $10^6 I_{\rm RL}=7.9003$ at $h=0.12$. For $L=576$, $J\Delta t=1/16$, and $h=0.12$, six readouts between $Jt_d=90$ and $160$ give $10^4 I_{\rm RR}=1.896$ to $1.912$ at $U_A$ and $10^6 I_{\rm RL}=7.98$ to $8.38$ at $U_B$.

To locate each peak we interpolate a quadratic through the largest sampled intensity and its two neighbors. At $L=384$ and $J\Delta t=1/32$, the RR and RL maxima are at $1.40J$ and $2.41J$ for $h=0.12$, and at $1.41J$ and $2.43J$ for $h=0.06$. The ratios $R(U_A)/R(U_B)$ from the same grid are $1.696$ and $1.707$, respectively. At $h=0.06$, halving the time step gives $1.707046$ on both the $L=384$ and $448$ rings to the precision shown.

On a ring of $432$ sites, moving the right-hand packet from $+40$ to $+100$ shifts the collision to $x=30$ at $Jt=70$. We read out the original packets at $Jt_d=100$ and the displaced packets at $Jt_d=130$, allowing the same flight time after the collision. With $h=0.12$ the RR and RL signals in the displaced case fall to $6.5\times10^{-4}$ and $9.1\times10^{-4}$ of the values for simultaneous arrival at the drive. For simultaneous arrival on the original $L=320$ ring, both signals closely follow $|\lambda|^2$ over the sampled values $\lambda/J=0.5,1,2,4$. At $\lambda=4J$ the RR window collects $3.0\times10^{-3}$ of the incident norm.

For the directional scan in Fig.~\ref{fig:packet}(c), we use $(k_1,k_2)=(5\pi/6,-2\pi/3)$ and place the packets at $x_j=-2Jt_c\sin k_j$ so that their centers reach the drive together at $Jt_c=52$. The parameters are $U=1.3J$, $\lambda=J$, $\Omega=2(1+\sqrt3)J$, $\sigma_x=7.5$, $L=384$, $J\Delta t=1/48$, and $Jt_d=120$. For windows centered at $(p_1,|p_2|)=(\pi/6,\pi/3)$, narrowing $h$ from $0.12$ to $0.06$ and then to $0.03$ reduces the RL-to-RR intensity ratio from $0.00785$ to $0.00200$ and then to $0.000699$. At $h=0.06$ this ratio changes by $0.31\%$ if we use $J\Delta t=1/24$. Increasing the packet width to $\sigma_x=14$ at $J\Delta t=1/48$ gives $0.00189$. For this one-way drive, displacing $p_1$ from $\pi/6$ by $-0.06$ or $+0.06$ and adjusting $p_2<0$ to stay on the shell gives RL intensities of $2.91\times10^{-8}$ and $2.28\times10^{-8}$, respectively. Farther along the same arm, at $p_1=\pi/12$, the intensity reaches $1.01\times10^{-6}$.

For the reverse-harmonic and real-drive tests at the two interaction peaks, we use the packets of Fig.~\ref{fig:packet}(a),(b), with $L=320$, $J\Delta t=1/16$, $Jt_d=100$, and $h=0.12$. We divide the real-drive RR probability at $U_A$ and RL probability at $U_B$ by $(g/J)^2$ and compare with the respective one-way intensities at $\lambda=J$ on the same grid. The differences are $+0.83\%$ and $-1.01\%$ at $g=J/8$, and $+0.21\%$ and $-0.27\%$ at $g=J/16$. For $g=J/8$ the RL window at $U_B$ gives one ideal coincidence per $8.1\times10^6$ incident pairs on average. Adding a reverse harmonic $0.05\lambda e^{-i\Omega t}$ to the one-way drive at $\lambda=J$ changes the RR intensity at $U_A$ and the RL intensity at $U_B$ by $+2.6\%$ and $-2.6\%$. The reverse step can also access the repulsively bound band if $U<E_i+\Omega<\sqrt{U^2+16J^2}$. For the incidence in Fig.~\ref{fig:energies} this requires $\sqrt{59}<U/J<5\sqrt3$, above both monochromatic peak values $U_A$ and $U_B$.

For the reverse-harmonic and real-drive tests of the directional scan in Fig.~\ref{fig:packet}(c), the incident momenta are $(5\pi/6,-2\pi/3)$ and $U=1.3J$. We use the directional-scan packets specified above, with $L=384$, $J\Delta t=1/48$, $Jt_d=120$, and $h=0.06$. Adding the same $5\%$ reverse harmonic, in phase with the energy-lowering harmonic at $t=0$, raises the central RR and RL intensities to $3.17\times10^{-6}$ and $1.28\times10^{-8}$, increases of $1.14\%$ and $105\%$, respectively. For the real drive $2g\cos(\Omega t)$ with $g=J/8$, the central probabilities are $4.915\times10^{-8}$ (RR) and $1.1408\times10^{-10}$ (RL), a ratio of 431. Moving the RL window along the same energy shell to $p_1=\pi/6-0.06$ or $\pi/6+0.06$ gives $4.6974\times10^{-10}$ or $3.8072\times10^{-10}$, respectively. At $g=J/16$ the central RR and RL probabilities are $1.225\times10^{-8}$ and $2.512\times10^{-11}$, a ratio of 488.

\bibliography{references}
\end{document}